\documentclass[10pt,journal,comsoc]{IEEEtran}

\ifCLASSOPTIONcompsoc
\usepackage[nocompress]{cite}
\else
  \usepackage{cite}
\fi
\usepackage{amsmath,amsfonts,amssymb,amsthm,mathtools}
\usepackage{graphicx}
\graphicspath{{figures/}}
\usepackage{array,booktabs,multirow}
\usepackage[noend]{algpseudocode}
\usepackage{comment}
\usepackage[svgnames]{xcolor}
\usepackage{url}
\usepackage{algorithm}
\usepackage[hidelinks]{hyperref}

\newcommand{\xbf}{x}
\newcommand{\zbf}{z}
\newcommand{\ebf}{e}
\newcommand{\fbfbar}{\bar{f}}
\newcommand{\Lcal}{\mathcal{L}}
\newcommand{\Pcal}{\mathcal{P}}
\newcommand{\Qcal}{\mathcal{Q}}

\newcommand{\Ebb}{\mathbb{E}}

\algrenewcommand\algorithmicrequire{\textbf{Input:}}
\algrenewcommand\algorithmicensure{\textbf{Output:}}

\newcommand{\Ht}{\mathcal{H}_{t}}
\newcommand{\chiS}{\chi_{S}}

\definecolor{brickred}{rgb}{0.8, 0.25, 0.33}

\title{PANDEN: Physics-Aware Neural Differential
Equations for Network Diffusion}

\author{Shuyang~Zhang,
        Yang~Yang,
        and~Xiaojing~Ye%
\IEEEcompsocitemizethanks{%
\IEEEcompsocthanksitem S. Zhang and Y. Yang are with the Department of Computational Mathematics, Science and Engineering, Michigan State University, East Lansing, MI, USA.\protect\\
E-mail: \{zhan2204, yangy5\}@msu.edu
\IEEEcompsocthanksitem X. Ye is with the Department of Mathematics and Statistics, Georgia State University, Atlanta, GA, USA.\protect\\
E-mail: xye@gsu.edu
}}

\IEEEtitleabstractindextext{%
\begin{abstract}
Continuous-time network diffusion arises in applications such as epidemic forecasting, information propagation, and cascading-failure
analysis. In practice, the underlying transmission network is often unobserved, and available data contains repeated cascades represented by their source nodes and infection times. We propose Physics-Aware Neural Differential Equations for Network Diffusion (PANDEN), a continuous-time framework that jointly recovers latent transmission structure and forecasts influence. PANDEN introduces a physics-aware bounded state- and history-dependent neural correction to represent higher-order correlation effects neglected by the mean-field approximation. By constraining this correction to modulate the mean-field propagation rate, PANDEN preserves progressive diffusion and maintains node-wise infection probabilities within their valid range without post-hoc clipping. The resulting dynamics are formulated as a neural ordinary differential equation (Neural ODE), which supports arbitrary or irregular observation times and memory-efficient adjoint-based training. We evaluate PANDEN with comparisons to several state-of-the-art methods on a variety of synthetic networks of different structures and densities
as well as on the real-world social network Weibo data. Across the settings where comparisons are available, PANDEN more accurately recovers the latent transmission matrix and generally achieves lower influence-forecasting error than the baselines. Its performance remains robust as network size and density increase while preserving valid infection probabilities.

\end{abstract}
}

\begin{document}
\maketitle
\IEEEdisplaynontitleabstractindextext
\IEEEpeerreviewmaketitle

\section{Introduction}
\IEEEPARstart{N}{etwork} diffusion models are widely used to describe how information, behaviors, failures, and infections propagate through social, technological, and biological systems. Accurately characterizing these propagation dynamics is important for many real-world decisions, such as forecasting epidemic outbreaks, tracking the spread of misinformation, and assessing the risk of cascading failures in infrastructure systems. In these applications, effective prediction and intervention depend not only on understanding how far a diffusion process may spread, but also on identifying the underlying transmission relationships that drive the propagation. In practice, however, the transmission network is often unobserved. Instead, we observe repeated spreading events, represented by their source nodes and infection times. From these observations, two fundamental tasks arise: \emph{structure recovery}, which seeks to infer the latent transmission network, and \emph{influence forecasting}, which predicts how the diffusion process evolves over time for a given source set. Because cascade observations record only the infected nodes and infection times, neither the transmission pathways nor the expected propagation dynamics can be directly observed. This motivates the development of a framework that can infer interpretable transmission relationships from repeated observations while also learning how the diffusion process evolves continuously over time, thereby supporting more reliable prediction and intervention in real-world systems.

\subsection{Literature Review}
Existing approaches to network diffusion can be broadly organized into three paradigms: model-based, data-driven, and hybrid methods. 
Model-based methods begin with an explicit mathematical description of the spreading mechanism. Early deterministic models, such as the susceptible-infected-recovered (SIR) model of Kermack and McKendrick \cite{kermack1927contribution}, describe the evolution of population-level states through prescribed dynamical equations, while stochastic epidemic models account for variability in individual transmission events \cite{bailey1953total,kendall1956deterministic,bartlett1956deterministic,bailey1957mathematical}. While these models provide interpretable descriptions of diffusion dynamics, their prescribed mechanisms can be restrictive when the underlying interaction structure and transmission behavior are unknown.

Model-based statistical methods infer latent transmission relationships by fitting probabilistic diffusion models to observed cascades\cite{gomez2010inferring,myers2010convexity,gomez-rodriguez2011Uncovering,du2012heterogeneous,gomezrodriguez2013survival,huang2025crosslayer}.
In particular, Gomez-Rodriguez et al. proposed NetRate\cite{gomez-rodriguez2011Uncovering}, which formulates network inference in continuous time and jointly estimates network connectivity and pairwise transmission rates from cascade timestamps. Other methods estimate the expected influence of a source set when the network structure and transmission parameters are available \cite{gomezrodriguez2012influencemax,du2013continest,zhu20232hop}. More recently, Huang et al. proposed FIM \cite{huang2024scalable}, a scalable continuous-time diffusion framework that supports both network inference and influence estimation. These approaches retain clear statistical or mechanistic interpretations, but their performance depends on prescribed transmission models or available network information. FIM, like the theoretical development in this paper, uses exponentially distributed edge-transmission times; many influence-estimation methods additionally require the underlying graph to be supplied \cite{gomezrodriguez2012influencemax,du2013continest,zhu20232hop}.

Another significant category, data-driven approaches, learns propagation patterns directly from observations or graph data without explicitly deriving the dynamics from a mechanistic diffusion equation \cite{du2014Influence,islam2018deepdiffuse,qiu2018deepinf,chen2019cascn,cao2020coupledgnn,panagopoulos2022iminfector}. These approaches learn representations of nodes or propagation histories for influence estimation and cascade prediction, including continuous-time popularity prediction using neural differential equations \cite{jing2025concat,yang2026nodept}. As an example, InfluLearner \cite{du2014Influence} learns influence functions from observed cascades using randomized basis functions for a specified prediction time point, but does not recover the underlying transmission network. Representation-learning approaches provide another strategy by encoding diffusion behavior into learned node representations\cite{panagopoulos2022iminfector,qiu2018deepinf,chen2024cassim, wang2017topolstm,zhao2020dce,zhou2020hid}. IMINFECTOR (short for Influence Maximization with INFluencer vECTORs)
\cite{panagopoulos2022iminfector}
learns source representations that characterize cascade-generating capacity and target representations that characterize susceptibility, and uses their compatibility to estimate diffusion probabilities for influence estimation and maximization. Within this broader representation-learning framework, graph neural network (GNN)-based methods aggregate information over graph-structured inputs \cite{qiu2018deepinf,chen2019cascn,cao2020coupledgnn,
xu2020casgcn,yuan2021dyhgcn,santos2023influence,wang2024goden,wang2022casseqgcn,chen2021graphattentioncascade, chen2022mucas,wang2022ccasgnn}. Specifically, graph convolutional networks \cite{kipf2017semi} provide a
general architecture for aggregating neighborhood information.
Diffusion-specific GNN methods use graph representations for
diffusion prediction \cite{qiu2018deepinf,chen2019cascn,cao2020coupledgnn}
and influence estimation \cite{santos2023influence,ko2025monstorplus}. These approaches provide considerable flexibility in learning complex propagation patterns; however, they either learn influence without explicitly recovering the transmission network or rely on a given graph structure, often together with a prescribed diffusion mechanism.

Seeking to combine the advantages of the two classes above, hybrid model-based and data-driven methods seek to preserve the interpretability of mechanistic diffusion models while using learning components to capture dynamics that are difficult to specify analytically\cite{cao2017deephawkes,yu2024physicsgcn,wan2025earth,he2020nmf}. Neural mean-field (NMF)\cite{he2020nmf} is particularly related to our setting. It starts from an interpretable mean-field approximation and introduces a learned memory correction to represent dependencies omitted by the mean-field closure, and this allows network structure and diffusion dynamics to be learned from cascade observations . However, the inference network induced by NMF does not impose physical constraint on its estimates and the predicted probabilities may be out of the range $[0,1]$ without proper hard thresholding.

Overall, model-based methods retain interpretable diffusion mechanisms but are often constrained by prescribed transmission assumptions, whereas data-driven methods provide greater flexibility but may rely on known network structure or sacrifice explicit mechanistic structure. Hybrid approaches partially bridge this gap, but existing formulations such as NMF do not enforce the physical probability and progressiveness constraints of the diffusion process. These limitations motivate a framework that preserves interpretable network dynamics while learning unresolved stochastic effects from data within a unified continuous-time formulation.

\subsection{Our Contributions}
Unconstrained diffusion models may violate the progressive nature of diffusion or produce node-wise infection probabilities outside the valid range $[0,1]$. To address this issue while jointly recovering latent transmission structure and forecasting continuous-time diffusion, 
we propose PANDEN
(\textbf{P}hysics-\textbf{A}ware \textbf{N}eural
\textbf{D}ifferential \textbf{E}quations for
\textbf{N}etwork Diffusion), a continuous-time implementation of
memory-aware diffusion dynamics for network inference and influence
forecasting. The main contributions of this work are summarized as
follows: 

\begin{itemize}
\item \textbf{Physics-aware state- and history-dependent neural correction.}
We introduce a bounded state- and history-dependent neural correction to account for unresolved higher-order correlation effects neglected by the mean-field approximation. The proposed formulation constrains the learned
correction to modulate the mean-field propagation rates while
preserving the progressive nature of the diffusion process. This design ensures that the predicted node-wise infection probabilities remain within the valid range \([0,1]\) throughout the diffusion trajectory without requiring post-hoc clipping.

\item \textbf{Adaptive Neural ODE implementation of the diffusion dynamics.}
PANDEN represents the mean-field, history, and neural-correction dynamics as a Neural ODE. This formulation is not tied to a prescribed temporal grid and allows predictions at arbitrary or irregular observation times. It also permits adaptive-step ODE solvers, which adjust their internal integration steps according to the numerical requirements of the evolution. When memory is limited,
PANDEN can additionally employ the adjoint method to compute
gradients without storing every intermediate state of the forward
ODE solve, reducing the memory required for training.

\end{itemize}

\section{Problem Formulation}
\subsection{Continuous-Time Diffusion Network Model}A continuous-time diffusion network model operates on a static directed graph $G=(V,E)$, with node set $V=\{1,\dots,n\}$  and edge set \(E \subset V \times V\). An ordered pair \((j,i) \in E\) means that node $j$ can transmit the information to node $i$. We write \([n]:=\{1,...,n\}\) and denote $\mathcal{N}_i:=\{j \in V:(j,i) \in E\}$ be the neighborhood of node $i$, that is, this set of nodes can infect $i$ directly. Self-edges are excluded, so
\((i,i)\notin E\) 
for all \(i\). In this paper, \(t \in [0,\infty)\) denotes the global time of the diffusion process, so that the propagation of information begins at $t=0$.

For each edge $(j,i)\in E$, let $\alpha_{ji}>0$ denote the
transmission rate from node $j$ to node $i$. Throughout the paper, we
assume that the corresponding transmission waiting time
$\tau_{ji}\geq0$ follows an exponential distribution with density
\[
p(\tau;\alpha_{ji})
=
\alpha_{ji}e^{-\alpha_{ji}\tau},
\qquad \tau\geq0.
\]
Notice that the expectation of $\tau_{ji}$ is $1/\alpha_{ji}$.
Thus, a larger $\alpha_{ji}$ corresponds to a shorter expected
transmission waiting time. If node $j$ is infected at time
$t_j$, it proposes the infection time $t_j+\tau_{ji}$ to node $i$; node $i$
is infected at the earliest proposal from its infected in-neighbors.
We collect the transmission rates in the entry-wise nonnegative  transmission matrix \(A=[A_{ij}]
\in
\mathbb{R}^{n\times n}\), where
\begin{equation}
A_{ij}=\begin{cases}
\alpha_{ji}, & (j,i)\in E,\\
0, & (j,i)\notin E.
\end{cases}
\label{eq:transmission-matrix}
\end{equation}
In particular, $A_{ii}=0$ because self-edges are excluded.
Therefore, the support of $A$ determines the directed transmission
structure, while its nonzero entries represent the corresponding
transmission rates.

Although the derivation in this paper assumes exponentially distributed edge-transmission waiting times $\tau_{ji}$, continuous-time diffusion processes can also be modeled using other transmission-time distributions, such as Rayleigh and Weibull distributions
\cite{gomez-rodriguez2011Uncovering,du2013continest}.
The proposed learning framework can in principle be applied to
cascade data generated under such alternative transmission
mechanisms.

\subsection{Stochastic Jump Process}

We model network diffusion as a stochastic jump process.
Given a source set $S$, that is, a collection of nodes from which
the propagation begins, let 
$\chi_S\in\{0,1\}^n$ denote its indicator vector. In the reminder of this section, $\chi_{S}$ is fixed and is omitted for notation simplicity, e.g., $X_{i}(t;\chiS)$ is written as $X_{i}(t)$, when no ambiguity arises.
The infection state of node $i$ at time $t$ for a diffusion process initialized from $S$ is
\(X_i(t)\in\{0,1\},\)
where $X_i(t;)=1$ means that node $i$ has been infected by
time $t$, whereas $X_i(t;)=0$ means that it remains
susceptible. The initial state is
\(
X(0;)=\chi_S.
\)
We collect the node states into
\begin{equation}
X(t;)=\left(X_1(t;),\ldots,X_n(t;)
\right)^\top
\in\{0,1\}^n.
\label{eq:stochastic-state}
\end{equation}

We assume the diffusion process is progressive, or equivalently, follows a susceptible-infection (SI) model, that is, once a node becomes infected, it remains infected. The transmission waiting times associated with distinct edges are assumed to be independent. Hence, the randomness of a cascade arises from the random transmission times along the edges. When an uninfected node is exposed to multiple infected neighbors, its infection time is determined by the first successful
transmission.

The state process
$X_i(t)$ is random and determined by the history $\Ht$, which is the realization of cascade initiated by $S$ up to time $t^{-}$. In particular, under the exponential model, the conditional intensity of $X_{i}(t)$ depends on the past only
through the infection states of node \(i\) and its neighbors immediately before time $t$, i.e., $N_i(t^-):=\{X_j(t^-):j\in\mathcal N_i\cup\{i\}\}$.
%
More precisely, the conditional infection intensity of node $i$ is
\begin{equation}
\lambda^*_i(t\mid\mathcal H_t)
:=\lim_{\Delta t\rightarrow0^+}\frac{1}{\Delta t}\mathbb{E}
\left[
X_i(t+\Delta t)-X_i(t)
\mid
\mathcal{H}_t
\right].
\label{eq:intensity-definition}
\end{equation}
Equivalently, the progressive process satisfies the small-time
relation 
\begin{equation}
\begin{aligned}
&\Pr\!\left(X_i(t+\Delta t)=1,\, X_i(t;)=0\mid\mathcal H_t\right)\\
&\qquad=\lambda_i^*(t\mid \mathcal{H}_t;)\Delta t+o(\Delta t),
\end{aligned}
\label{eq:prob-inst-change}
\end{equation}
where
$o(\Delta t)/\Delta t\rightarrow0$
as $\Delta t\rightarrow0^+$.
Thus, $\lambda_i^*(t\mid\mathcal{H}_t)$ is the instantaneous infection rate of node $i$, conditional on the
cascade history $\mathcal{H}_t$. Averaging over all possible histories gives
\begin{equation}
x_i'(t)=\mathbb{E}\!\left[
\lambda_i^*(t\mid\mathcal{H}_t)\right],
\label{eq:mean-intensity}
\end{equation}
where the expectation is taken with respect to $\Ht$.

Under the exponential transmission model, the memoryless property
of the exponential distribution implies that every currently
infected neighbor $j\in\mathcal{N}_i$ independently transmits toward
node $i$ at rate $\alpha_{ji}$. The minimum of these independent exponential waiting times is exponentially distributed with total rate
\(
\sum_{j\in\mathcal N_i}\alpha_{ji}X_j(t)
\) \cite{he2020nmf}.
Therefore, the conditional probability that a susceptible node \(i\) becomes infected during the short interval \((t,t+\Delta t]\) is
\begin{align}
&\Pr\!\left(X_i(t+\Delta t)=1,\,X_i(t)=0\mid\mathcal{H}_t\right)\nonumber\\
&\quad=\bigl(1-X_i(t)\bigr)\left[1-\exp\!\left(-\Delta t\sum_{j\in\mathcal{N}_i}\alpha_{ji}X_j(t)\right)\right].
\end{align}
Dividing by $\Delta t$ and taking $\Delta t\to0^+$ yields
\begin{equation}
\begin{aligned}
\lambda_i^*(t\mid\mathcal{H}_t)
&=
\bigl(1-X_i(t)\bigr)
\sum_{j\in\mathcal{N}_i}
\alpha_{ji}X_j(t)\\
&=
\bigl(1-X_i(t)\bigr)
\sum_{j=1}^{n}
A_{ij}X_j(t).
\end{aligned}
\label{eq:exact-intensity}
\end{equation}

The factor $1-X_i(t)$ ensures that only a susceptible node $i$
can become infected, while the sum gives the total
instantaneous transmission rate contributed by the infected
in-neighbors.

Equation~\eqref{eq:exact-intensity} is exact under the exponential
transmission model. For non-exponential transmission-time
distributions, the process is generally non-Markovian and the
infection intensity may additionally depend on the elapsed times
associated with previous infections, and Equation~\eqref{eq:exact-intensity} acts as an effective approximation\cite{gomez-rodriguez2011Uncovering}.

\subsection{Data}
In practice, diffusion data are commonly observed as cascades rather than complete transmission pathways. For example, when a post spreads through an online social network, one may observe the original poster and the times at which other users repost the content, while the specific user-to-user transmission responsible for each repost is generally unknown. We therefore represent each observed diffusion event by its source set and node infection times.

The observed dataset is
\begin{equation}
\mathcal{D}
=
\{C_k\}_{k=1}^{K},
\label{eq:cascade-dataset}
\end{equation}
where the $K$ cascades are independent realizations and
\begin{equation}
C_k=\left(S_k,\tau^{(k)}
\right),
\quad
\tau^{(k)}=\left(\tau_1^{(k)},\ldots,\tau_n^{(k)}
\right)\in[0,\infty]^n.
\label{eq:cascade-definition}
\end{equation}
Here, $S_k$ is the source set of cascade $k$, and
\(\tau_i^{(k)}:=\inf\left\{t\geq0:
X_i(t;\chi_{S_k})=1\right\}
\label{eq:first-infection-time}
\)
denotes the time node $i$ becomes infected.
All cascades are assumed to be generated from the same (unknown latent
transmission matrix $A$.

Cascades are observed over a finite window $[0,T]$, and a node that
has not been infected by time $T$ is recorded with
$\tau_i^{(k)}=\infty$. To compare a cascade against a model
prediction, we evaluate it at the $M+1$ observation times
$0=t_0<t_1<\cdots<t_M=T$, indexed by $m\in\{0,\ldots,M\}$, and ask,
at each of them, which nodes had already been infected:
\begin{equation}
\widehat{x}_i^{(k)}(t_m)
:=\mathbf{1}\left\{\tau_i^{(k)}\leq t_m
\right\},\qquad
\widehat{x}^{(k)}(t_m)\in\{0,1\}^n.
\label{eq:observed-binary-state}
\end{equation}
A cascade is therefore stored as the pair $C_k=(S_k,\tau^{(k)})$.

\subsection{Quantities of Interest}

For a source set $S$, we consider the expected infection
probability,
\begin{equation}
\begin{aligned}
x_i(t;\chi_S)&:=\Pr\{X_i(t;\chi_S)=1\}
=\mathbb{E}[X_i(t;\chi_S)],\\x(t;\chi_S)&=\mathbb{E}[X(t;\chi_S)]
\in[0,1]^n,
\end{aligned}
\label{eq:infection-probability}
\end{equation}
and the influence
\begin{equation}
\sigma(t;S):=\mathbb{E}
\left[\sum_{i=1}^{n}X_i(t;\chi_S)\right]
=\mathbf{1}^{\top}x(t;\chi_S),
\label{eq:influence}
\end{equation}
and it is the expected number of nodes infected by time $t$. The expectations in \eqref{eq:infection-probability} and \eqref{eq:influence} are again with respect to $\Ht$.

Neither the transmission matrix $A$ nor the edge set $E$ is
observed; the available data consist only of $\mathcal{D}$.
Given $\mathcal{D}$, our goal is the following two:
\begin{enumerate}
    \item \emph{structure recovery}: recover the support of $A$
    and the corresponding transmission rates; and
    \item \emph{influence forecasting}: estimate
     $\sigma(t;S)$ at arbitrary
    $t\in[0,T]$, including for source sets $S$ not observed
    during training.
\end{enumerate}

\section{Methodology}
This section develops PANDEN from the continuous-time stochastic
diffusion process described above. We first derive the exact
evolution of the marginal infection probabilities. We then introduce
the mean-field approximation and show that its vector field provides
a natural upper bound on the exact progressive dynamics. Next, we
use the Mori--Zwanzig formalism to motivate a finite-dimensional
history representation for unresolved higher-order effects. Based on
these observations, we construct a physics-aware neural
correction and formulate the resulting dynamics as a Neural ODE.
Finally, we describe the training procedure for jointly learning the
diffusion dynamics and latent transmission structure.

\subsection{Exact Evolution of the Infection Probabilities}
Recall the conditional infection intensity in Equation~\eqref{eq:exact-intensity} and the expected
infection probability $x_i(t;\chi_S)$ defined in Equation~\eqref{eq:infection-probability}.
Taking expectation in Equation~\eqref{eq:exact-intensity} and using
Equation~\eqref{eq:mean-intensity} gives 
\begin{align}
x_i'(t)
&=
\mathbb{E}
\left[
\left(1-X_i(t)\right)
\sum_{j\in\mathcal{N}_i}
\alpha_{ji}X_j(t)
\right]
\nonumber\\
&=
\sum_{j\in\mathcal{N}_i}
\alpha_{ji}
\mathbb{E}
\left[
X_j(t)-X_i(t)X_j(t)
\right]
\nonumber\\
&=
\sum_{j\in\mathcal{N}_i}
\alpha_{ji}
\left(
x_j(t)-x_{ij}(t)
\right) \nonumber \\
& =
\sum_{j=1}^{n}
A_{ij}
\left(
x_j(t)-x_{ij}(t)
\right),
\label{eq:exact-first-moment}
\end{align}
where the second line exchanges expectation and the finite sum by
linearity, the third uses Equation~\eqref{eq:infection-probability} together with
\begin{equation}
x_{ij}(t)
:=
\mathbb{E}[X_i(t)X_j(t)]
=
\Pr\{X_i(t)=1,X_j(t)=1\}
\label{eq:pairwise-joint}
\end{equation}
for the pairwise joint infection probability, and the last rewrites
the neighborhood sum as a full sum using the transmission matrix
$A$, whose $i$th row contains the transmission rates of the
edges entering node $i$.

Equation~\eqref{eq:exact-first-moment} is exact but not closed: the
evolution of the first moments $x_i$ depends on the second moments
$x_{ij}$, whose evolution in turn depends on higher-order moments,
ultimately yielding a moment hierarchy with up to $2^n$ dimensions.

\subsection{Mean-Field Approximation}
To make the discarded dependence explicit, define
\begin{equation}
e_{ij}(t):=x_{ij}(t)-x_i(t)x_j(t)=
\operatorname{Cov}\!\left(X_i(t),X_j(t)\right).
\label{eq:pairwise-covariance}
\end{equation}
For the SI model,
\begin{align*}
    e_{ij} 
    & = x_{ij}(t) - x_{i}(t) x_{j}(t) \\
    & = \Ebb[X_{i}(t)X_{j}(t)] - \Ebb[X_{i}(t)] \Ebb[X_{j}(t)] \\
    & = \Pr(X_{i}(t)=1, X_{j}(t) = 1) - \Pr(X_{i}(t)=1)\Pr(X_{j}(t)=1) \\
    & = \Pr(X_{i}(t)=1|X_{j}(t)=1)\Pr( X_{j}(t) = 1) \\
    & \qquad - \Pr(X_{i}(t)=1)\Pr(X_{j}(t)=1) \\
    & = \bigl( \Pr(X_{i}(t)=1|X_{j}(t)=1) - \Pr(X_{i}(t)=1) \bigr) \Pr(X_{j}(t) = 1) \\
    & \ge 0,
\end{align*}
where the third equation is due to $X_{i}(t)$ can only be 1 or 0 for any $i$ at any $t$, and the inequality is from $\Pr(X_{i}(t)=1|X_{j}(t)=1) \ge \Pr(X_{i}(t)=1)$ since the probability of the node $i$ being infected at time $t$ conditioning on its parent node $j$ being also infected is no smaller than the unconditioned probability $\Pr(X_{i}(t)=1)$.
Equivalently,
\begin{equation}
\mathbb{E}[X_i(t)X_j(t)]
\geq
\mathbb{E}[X_i(t)]\mathbb{E}[X_j(t)],
\label{eq:positive-association}
\end{equation}

Substituting
$x_{ij}(t)=x_i(t)x_j(t)+e_{ij}(t)$
into Equation~\eqref{eq:exact-first-moment} gives the exact decomposition\cite{he2020nmf}
\begin{equation}
x_i'(t)
=
[f(x(t);A)]_i
-
\sum_{j=1}^{n}A_{ij}e_{ij}(t),
\label{eq:exact-mean-field-decomposition}
\end{equation}
where the mean-field vector field is
\begin{equation}
f(x;A)
:=
Ax-\operatorname{diag}(x)Ax
=
(\mathbf{1}-x)\odot Ax,
\label{eq:mean-field-vector-field}
\end{equation}
or componentwise,
\begin{equation}
[f(x;A)]_i
=
\sum_{j\in\mathcal{N}_i}
\alpha_{ji}x_j(t)
\left(1-x_i(t)\right).
\label{eq:mean-field-component}
\end{equation}
Here, $\operatorname{diag}(x)$ denotes the diagonal matrix whose
diagonal entries are the components of $x$, $\mathbf{1}$ is the
all-ones vector, and $\odot$ denotes componentwise multiplication.

The mean-field approximation neglects higher-order statistical dependencies by approximating the pairwise moments as products of the corresponding first moments, \(x_{ij}(t) \approx x_i(t)x_j(t)\), or equivalently, \(e_{ij}(t) \approx 0\)\cite{he2020nmf}. The exact dynamics are then approximated by 
\begin{equation}
x_i'(t)\approx[f(x(t);A)]_i.
\label{eq:mean-field-approx}
\end{equation}

Since $A_{ij}\geq0$ and $e_{ij}(t)\geq0$, the correction term in
\eqref{eq:exact-mean-field-decomposition} is nonnegative. Therefore,
\begin{equation}
x_i'(t)
\leq
[f(x(t);A)]_i.
\label{eq:mean-field-upper-bound}
\end{equation}
Moreover, because the diffusion process is progressive,
\begin{equation}
x_i'(t)=\mathbb{E}[\lambda_i^*(t\mid\mathcal H_t)]\geq0.
\end{equation}
Combining these two properties gives
\begin{equation}
0
\leq
x_i'(t)
\leq
[f(x(t);A)]_i.
\label{eq:mean-field-rate-bound}
\end{equation}

Equation~\eqref{eq:mean-field-rate-bound} shows that the exact infection-probability growth rate is bounded
between zero and the corresponding mean-field rate, while neglecting
the pairwise correlations entirely recovers the 
dynamics defined by classical mean-field theory. 

\subsection{Memory Representation via Mori--Zwanzig (MZ) Formalism}

The correction to the mean-field dynamics is not determined by
$x(t)$ alone: the discarded covariances $e_{ij}(t)$ are themselves
dynamic variables driven by the past evolution of the process.
Let $z(t):=[x(t);e(t)]$ denote the full moment state. 
Then $z(t)$ follows a nonlinear differential equation $\zbf'(t) = \fbfbar(\zbf)$ where $\fbfbar(\zbf) \in \mathbb{R}^{2^{n}}$~\cite[Theorem~1]{he2020nmf}, which is computational intractable due to the curse of dimensionality. To overcome this issue , we define the Liouville operator $\Lcal$ such that $\Lcal[g](\zbf) := \fbfbar(\zbf) \cdot \nabla_{\zbf}g(\zbf)$ for any real-valued function $g$ of $\zbf$. Let $e^{t\Lcal}$ be the Koopman operator associated with $\Lcal$ such that $e^{t\Lcal}g(\zbf(0)) = g(\zbf(s))$. Then $\Lcal$ is known to satisfy the semi-group property for all $g$, i.e., $e^{t \Lcal} g (\zbf) = g( e^{t \Lcal} \zbf)$.
Now consider the projection operator $\Pcal$ as the truncation such that $(\Pcal g)(\zbf) = (\Pcal g)([\xbf;\ebf]) = g([\xbf;0])$ for any $\zbf=[\xbf;\ebf]$, and its orthogonal complement as $\Qcal = I - \Pcal$ where $I$ is the identity operator. See \cite{he2020nmf} for details.

Applying the
Mori--Zwanzig (MZ) projection to the resolved variables $x$ gives the
exact generalized Langevin equation~\cite[Theorem~2]{he2020nmf}
\begin{equation}
x'(t)
=
f(x(t);A)
+
\int_0^t
k(t-s,x(s))\,ds,
\label{eq:gle}
\end{equation}
where the memory kernel $k$ summarizes the influence of unresolved
higher-order moments. This equation follows from the classical
Mori--Zwanzig formalism~\cite{Mori1965,Zwanzig1960}. However, \eqref{eq:gle} suggests a viable approximation of the integral by a convolved history of $x(t)$.

Because the exact memory kernel is unavailable, we approximate its dependence on past states using the matrix-exponential kernel adopted in~\cite[Theorem~3]{he2020nmf},
\(
K(\tau):=\sum_{\ell=1}^{L}B_\ell e^{-C_\ell\tau}
\), and $\{(B_{\ell},C_{\ell}): \ell \in [L] \}$ consists of the weight and decay rate matrices to be learned from cascade data. Notice that, for each
$\ell$, we require $B_\ell,C_\ell\in\mathbb{R}^{n\times n}$
to satisfy the commutativity condition:
\begin{equation}
B_\ell C_\ell=C_\ell B_\ell.
\label{eq:commutativity}
\end{equation}
Then we parameterize $h_{\ell}$ as
\begin{equation}
h_\ell(t)
:=
\int_0^t
B_\ell e^{-C_\ell(t-s)}x(s)\,ds,
\label{eq:history-state}
\end{equation}
Here, $\ell$ indexes the memory channels, and $L$ controls the number
of exponential modes used to summarize the past diffusion trajectory.

Differentiating \eqref{eq:history-state} using the Leibniz integral
rule gives
\begin{align}
h_\ell'(t)
&=
B_\ell x(t)
+
\int_0^t
\frac{\partial}{\partial t}
\left[
B_\ell e^{-C_\ell(t-s)}x(s)
\right]ds
\nonumber\\
&=
B_\ell x(t)
-
\int_0^t
B_\ell C_\ell e^{-C_\ell(t-s)}x(s)\,ds
\nonumber\\
&=
B_\ell x(t)
-
C_\ell
\int_0^t
B_\ell e^{-C_\ell(t-s)}x(s)\,ds
\nonumber\\
&=
B_\ell x(t)-C_\ell h_\ell(t),
\label{eq:history-ode}
\end{align}

We collect the history channels as
\begin{equation}
h(t)
:=
[h_1(t);\ldots;h_L(t)].
\label{eq:stacked-history}
\end{equation}
The exponential representation converts the convolutional memory
term into a finite-dimensional ODE for  $h(t)$.

\subsection{Physics-Aware Neural Correction}
Equation~\eqref{eq:exact-mean-field-decomposition} shows that the
exact first-moment dynamics differ from the mean-field vector field
through the correlation term
$\sum_{j=1}^{n}A_{ij}e_{ij}(t)$. From
\eqref{eq:mean-field-rate-bound}, this unresolved contribution is
bounded.
Modeling the covariances $e_{ij}(t)$ directly is impractical: there
are $\mathcal{O}(n^2)$ pairwise terms, and their evolution depends on
third- and higher-order moments. PANDEN therefore learns the effect
of these unresolved higher-order correlations through a bounded
state- and history-dependent correction to the mean-field dynamics.

We first consider
\begin{equation}
x'(t)
=
f(x(t);A)
\odot
\left[
\mathbf{1}
-
\varepsilon_\eta(x(t),h(t))
\right],
\label{eq:simple-neural-correction}
\end{equation}
where $\varepsilon_\eta(x,h)$ is a neural network with trainable
parameters $\eta$ whose output is constrained to
\(
\varepsilon_\eta(x,h)\in[0,1]^n.
\)
In our implementation, the output constraint is enforced using a
sigmoid activation.

To allow the correction for each node to incorporate information
from multiple nodes, we further introduce a trainable weight matrix
$W\in\mathbb{R}^{n\times n}$ and define
\begin{equation}
\widetilde{f}(x,h;A,W,\eta)
:=
f(x;A)
\odot
\left[
\mathbf{1}
-
W\varepsilon_\eta(x,h)
\right].
\label{eq:weighted-neural-correction}
\end{equation}
The matrix $W$ is constrained to be nonnegative with each row summing
to one. Consequently, each row of $W$ defines a convex combination
of the bounded neural correction signals. These constraints ensure
that
$W\varepsilon_\eta(x,h)\in[0,1]^n$,
which is required to preserve the rate bound in Equation 
\eqref{eq:mean-field-rate-bound}. 
Let $w_i^\top$ denote the $i$th row of $W$. Since
$w_i\geq0$, $\mathbf{1}^{\top}w_i=1$, and
$\varepsilon_\eta(x,h)\in[0,1]^n$, we have
\begin{equation}
0\leq\left\langle w_i,
\varepsilon_\eta(x,h)
\right\rangle \leq1.
\label{eq:weighted-correction-bound}
\end{equation}
Therefore, the corrected dynamics of node $i$ satisfy
\begin{equation}
x_i'(t)=[f(x(t);A)]_i\left[1-\left\langle w_i,
\varepsilon_\eta(x(t),h(t))
\right\rangle
\right].
\label{eq:corrected-node-dynamics}
\end{equation}
For $x(t)\in[0,1]^n$ and $A$ is nonnegative, the mean-field term satisfies
\begin{equation}
[f(x(t);A)]_i
=
\sum_{j\in\mathcal{N}_i}
\alpha_{ji}x_j(t)
\left(1-x_i(t)\right)
\geq0.
\label{eq:positive-mean-field}
\end{equation}
Equations~\eqref{eq:weighted-correction-bound} and 
\eqref{eq:positive-mean-field} therefore show that the proposed
dynamics satisfies the same rate bound as the exact dynamics
in~\eqref{eq:mean-field-rate-bound}.
Thus, the learned correction preserves the structural bound derived
from the exact dynamics rather than introducing an unconstrained
perturbation to the mean-field model.

This structure also guarantees that the predicted infection
probabilities remain in their valid range. At the upper boundary
$x_i(t)=1$, the factor $1-x_i(t)$ in
\eqref{eq:positive-mean-field} gives $x_i'(t)=0$.
At the lower boundary $x_i(t)=0$,
\eqref{eq:mean-field-rate-bound} gives $x_i'(t)\geq0$.
Therefore, if $x(0)\in[0,1]^n$, the domain $[0,1]^n$ is positively
invariant under the proposed dynamics. The learned correction thus
preserves the progressive diffusion structure and maintains valid
node-wise infection probabilities without post-hoc clipping.

Combining the corrected mean-field dynamics with the history dynamics
in \eqref{eq:history-ode} gives the proposed PANDEN system:
\begin{equation}
\begin{bmatrix}
x'(t)\\
h_{\ell}'(t)
\end{bmatrix}
=
\begin{bmatrix}
f(x(t);A)\odot\left[\mathbf{1}-W\varepsilon_\eta(x(t),h(t))\right]\\
B_\ell x(t)-C_\ell h_\ell(t)
\end{bmatrix},
\label{eq:panden-system}
\end{equation}

The initial conditions are
\[
x(0)=\chi_S,
\qquad
h_{\ell}(0)=0,
\quad \ell=1,\ldots,L.
\]
where we collect the $L$ history channels into
$h(t):=[h_1(t);\ldots;h_L(t)]$.
The trainable parameter set is
\(
\theta=(A,W,B,C,\eta),
\label{eq:panden-parameters}
\)
where $B:=(B_{\ell})_{\ell=1}^{L}$ and $C:=(C_{\ell})_{\ell=1}^{L}$. Notice that $A$ can be omitted when the transmission network is known.

\subsection{Neural ODE Training}
A Neural Ordinary Differential Equation (Neural ODE) represents a
time-evolving state as the solution of an initial-value problem whose
vector field contains trainable components~\cite{chen2018neural}.
In our model, define 
\(
\zeta(t):=[x(t);h(t)]
\).

The system in Equation~\eqref{eq:panden-system} can then be
written as
\begin{equation}
\zeta'(t)=F(\zeta(t);\theta),
\qquad \zeta(0)=[\chi_S;0],
\label{eq:mfn-neural-ode}
\end{equation}
where 
\begin{equation}
\begin{aligned}
F(\zeta;\theta)&:=
\begin{bmatrix}
f(x(t);A)\odot\left[\mathbf{1}-W\varepsilon_\eta(x(t),h(t))\right]\\
B_\ell x(t)-C_\ell h_\ell(t)
\end{bmatrix},\\[-2pt]
\theta&=(A,W,B,C,\eta).
\end{aligned}
\label{eq:mfnODE}
\end{equation}
Thus, Neural ODE can be applied to Equation~\eqref{eq:mfnODE}. Neural ODEs offer three generic advantages. First, it defines the diffusion dynamics continuously in time, and allows predictions at arbitrary time points without retraining the model. Second, the same parameters are shared over the entire trajectory rather than assigning different parameters to different discrete time steps. Third, numerical ODE solvers naturally accommodate cascade observations collected at irregular times. 
In the proposed PANDEN, the mean-field dynamics provides an interpretable mechanistic structure, the history state represents the unresolved memory effects, and the neural network provides a flexible correction for the higher-order correlations omitted by the mean-field approximation.

At observation time \(t_m\)
\begin{equation}
\begin{aligned}
\zeta_\theta(t_m)
&=\zeta(0)+\int_0^{t_m}F(\zeta_\theta(s);\theta)\,ds\\
&=\operatorname{ODESolve}\left(F,\zeta(0),0,t_m;\theta\right).
\end{aligned}
\label{eq:neural-ode}
\end{equation}
The first \(n\) components of \(\zeta_\theta(t_m)\) give the predicted
infection probabilities \(x_\theta(t_m)\). The continuous-time
formulation allows predictions at arbitrary or irregular observation
times and shares the same parameters over the entire trajectory.

Let $\mathcal{S}_{\mathrm{tr}}$ collect the distinct source
sets in the training data. For each $S\in\mathcal{S}_{\mathrm{tr}}$,
let $\mathcal{I}_S=\{k:S_k=S\}$ be the observed cascades
initialized from $S$. The empirical infection probabilities
are obtained by averaging their states:
\begin{equation}
\bar{x}_S(t_m)=\frac{1}{|\mathcal{I}_S|}
\sum_{k\in\mathcal{I}_S}\widehat{x}^{(k)}(t_m).
\label{eq:empirical-infection}
\end{equation}
These empirical probabilities serve as the training targets
in Algorithm~\ref{alg:panden}. 
Let $R=|\mathcal{S}_{\mathrm{tr}}|$ be the number
of distinct source sets in the training data. The mean-squared error between
the predicted and empirical infection probabilities is
defined as
\begin{equation}
\mathcal{L}_{\mathrm{MSE}}(\theta)
=\frac{1}{R(M+1)n}
\sum_{S\in\mathcal{S}_{\mathrm{tr}}}
\sum_{m=0}^{M}
\left\|x_\theta(t_m;S)-\bar{x}_S(t_m)
\right\|_2^2,
\label{eq:neural-ode-mse}
\end{equation}
where $x_\theta(t_m;S)$ denotes the predicted infection
probability vector at time $t_m$ for source set $S$.
Here,  $M+1$ is the number
of observation times, including $t_0=0$. The loss averages
the squared errors over source sets, observation times,
and nodes.

The model is trained by minimizing the regularized objective
\begin{equation}
\mathcal{J}(\theta)=\mathcal{L}_{\mathrm{MSE}}(\theta)+\lambda_A\|A\|_1,
\label{eq:neural-ode-objective}
\end{equation}
where $\lambda_A>0$ is a manually chosen regularization
weight and $\|A\|_1=\sum_{i,j}|A_{ij}|$ promotes sparsity
in $A$.


\subsection{Differentiation Through the Neural ODE}
Training requires differentiating
\(\mathcal{J}(\theta)\) through the ODE solution in
\eqref{eq:neural-ode}. The gradients can be computed by
direct differentiation through the numerical solver or by the
continuous adjoint method~\cite{chen2018neural}. Define
\(
a(t):=\frac{\partial\mathcal{J}}{\partial \zeta(t)}.
\label{eq:adjoint-definition}
\)
Given the observation-time grid $(t_m)_{m=0}^{M}$, the adjoint is integrated backward in time and, on each open interval \(t\in(t_{m-1},t_m)\), satisfies
\begin{equation}
a'(t)=-\left[
\frac{\partial F}{\partial \zeta}
(\zeta(t);\theta)
\right]^{\!\top}
a(t),
\label{eq:adjoint-equation}
\end{equation}
with terminal value $a(T) = \frac{\partial \mathcal{J}}{\partial \zeta(T)}$ obtained from \eqref{eq:neural-ode}.
At each observation time, the
adjoint incorporates the corresponding loss contribution. This
permits \(A\), \(W\), \(B\), \(C\), and \(\eta\) to be trained
jointly using gradient-based optimization.
When the adjoint method is used, gradients are computed
by solving the adjoint ODE \eqref{eq:adjoint-equation} backward in time without storing every
intermediate state of the forward numerical solver, thereby reducing
memory usage \cite{chen2018neural}. Algorithm~\ref{alg:panden} summarizes the PANDEN training and inference procedure.

\begin{algorithm}[!t]
\caption{PANDEN training for network inference and influence estimation}
\label{alg:panden}
\small
\begin{algorithmic}[1]

\Require
$\mathcal{D}=\{C_k\}_{k=1}^{K}$,
$\{t_m\}_{m=0}^{M}$, regularization weight $\lambda_A$,
learning rate $\kappa$, and batch size $b$
\Ensure Learned parameters $\theta^\star$

\State Group cascades by their distinct source sets
to obtain $\mathcal{S}_{\mathrm{tr}}$

\For{each unique source set $S$}
    \State Compute $\bar{x}_S(t_m)$ for $m=0,\ldots,M$
    using~\eqref{eq:empirical-infection}
\EndFor

\State Initialize $\theta=(A,W,B,C,\eta)$

\For{each training epoch}
    \State Shuffle $\mathcal{S}_{\mathrm{tr}}$ and divide it
    into mini-batches of at most $b$ source sets
    \For{each mini-batch $\mathcal{B}$}
        \For{each source set $S\in\mathcal{B}$}
            \State Set $\zeta_S(0)=[\chi_S;0]$
            \State Solve~\eqref{eq:mfn-neural-ode} at
            $\{t_m\}_{m=0}^{M}$ to obtain $x_\theta(t_m;S)$
        \EndFor
        \State Evaluate $\mathcal{J}(\theta)$
        using~\eqref{eq:neural-ode-mse}
        and~\eqref{eq:neural-ode-objective},
        with $\mathcal{S}_{\mathrm{tr}}$ replaced by
        $\mathcal{B}$ and $R$ by $|\mathcal{B}|$
        \State Compute $\nabla_\theta\mathcal{J}(\theta)$
        (optionally using~\eqref{eq:adjoint-equation})
        \State Update
        $\theta\leftarrow\theta-
        \kappa\nabla_\theta\mathcal{J}(\theta)$
    \EndFor
\EndFor

\end{algorithmic}
\end{algorithm}

\section{Experiments}
In all experiments, we use a single memory channel, $L=1$. The
history dynamics therefore reduce to
\(
h'(t)=Bx(t)-Ch(t).
\)

\subsection{Synthetic Experiment}
The goal of this experiment is to evaluate the performance of PANDEN in
recovering the latent transmission matrix $A$ from synthetic diffusion
cascades. We compare PANDEN with several other methods including NetRate\footnote{\url{https://people.tuebingen.mpg.de/manuelgr/netrate/}}
\cite{gomez-rodriguez2011Uncovering}, FIM\footnote{\url{https://github.com/kkhuang81/FIM}}
\cite{huang2024scalable}, and NMF\footnote{\url{https://github.com/ShushanHe/neural-mf}}
\cite{he2020nmf}. NetRate is a widely used baseline that infers network
structure from observed diffusion cascades using a continuous-time diffusion model. 
FIM is a statistical framework that assumes exponentially distributed edge transmission times and infers the network from observed cascades.
NMF models diffusion dynamics using the mean-field assumption through a structured
RNN.

We consider three synthetic network structures: random, hierarchical,
and core-periphery. Each graph is generated using the Kronecker graph generator implemented in the Stanford Network Analysis Platform (SNAP))\footnote{\url{https://snap.stanford.edu/}}
\cite{Leskovec2016SNAP}. 
Specifically, the Kronecker initiator matrices in SNAP are defined as 
$[0.5,0.5;0.5,0.5]$ for the random network,
$[0.9,0.1;0.1,0.9]$ for the hierarchical network, and
$[0.9,0.5;0.5,0.3]$ for the core-periphery network. 
The entries of these matrices determine the edge-generation probabilities in the
Kronecker graph construction. For the 128-node setting, each graph contains 813 directed edges. Infection times along edges follow an exponential distribution. Specifically, the transmission time $\tau_{ji}$ on the edge $(j,i) \in E$ follows \(\mathrm{Exp}(1/b_{ji})\), where \(b_{ji}\sim\mathrm{Uniform}(1,10)\).

We generate 1,000 source sets by randomly
selecting 1 to 10 nodes as the source set $S$, and for each source set we generate 10 cascades. For each network structure, we generate five independent network instances and report the average recovery performance across the five networks.
Then, we evaluate structure recovery using the correlation between the
ground-truth transmission matrix $A$ and the recovered matrix
$\hat{A}$:
\[
  \text{Corr}(A, \tilde{A}) = \frac{\operatorname{tr}((\tilde{A})^T A)}{\|\tilde{A}\|_F \, \|A\|_F} .
\]
This metric measures the normalized similarity between the recovered and ground-truth transmission matrices, with larger values indicating better agreement.

\begin{figure*}[!t]
  \centering
  \includegraphics[width=\textwidth]{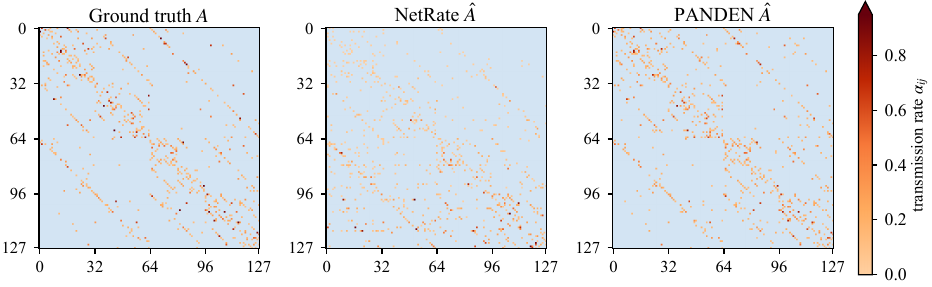}
  \caption{Recovered $\hat{A}$ matrices on the 128-node, 813-edge
hierarchical network ($\sim$5\% edge density): ground-truth $A$ (left),
NetRate's $\hat{A}$ (center), and PANDEN's $\hat{A}$ (right).}
  \label{fig:128_reconstructed}
\end{figure*}

Table~\ref{tab:netinf-results} reports the results on the 128-node
networks. PANDEN achieves correlations of $0.9590$, $0.9635$, and
$0.9122$ on the random, hierarchical, and core-periphery networks,
respectively, and outperforms NetRate across all three network
structures. Figure~\ref{fig:128_reconstructed} further shows that
PANDEN more closely recovers the hierarchical structure of the
ground-truth transmission matrix.

We further evaluate structure recovery as the network size and density
increase. Using the same Kronecker parameters and cascade-generation
settings, we generate hierarchical and core-periphery networks with
512 and 1024 nodes. The 512-node graphs contain 15,360 directed edges,
and the 1024-node graphs contain 30,720 directed edges, corresponding
to an average directed degree of 30. NetRate is omitted from these
larger experiments because of its high computational cost: after 48 hours, it had completed edge transmission-rate estimation for only approximately \(9\%\) of the nodes.
Therefore, PANDEN is compared with FIM and NMF in these settings.
For each network type and size, we conduct five independent experiments
and report the mean correlation in Table~\ref{tab:dense-correlation}.

PANDEN achieves the highest correlation in every setting for which all methods return results. Its advantage remains clear as the network size increases to 1024 nodes. For NMF on the 1024-node core-periphery graph, only one of the five runs completed successfully; the other four failed because the model outputs violated the \([0,1]\) input requirement of the loss function. Therefore, the value marked by $\dagger$ corresponds to the single successful run rather than the mean over five runs and should therefore be interpreted with caution. FIM, on the other hand, relies on an exponential assumption for edge transmission times. In dense networks, many competing transmission pathways can explain the same observed cascade, so the exponential distribution assumption alone may not be sufficient to distinguish the underlying edge structure. 

Overall, these experiments highlight several advantages of PANDEN. Compared with NetRate, PANDEN achieves higher structure-recovery accuracy across all three 128-node network structures. Compared with FIM, PANDEN provides greater modeling flexibility beyond a fixed exponential transmission-time assumption and achieves more accurate recovery on dense networks. Finally, unlike NMF, which exhibits numerical instability for certain network structures, PANDEN avoids invalid probability values by design and remains stable and accurate as the network size and density increase.

\begin{table}[t]
  \centering
  \caption{813-edge network ($\sim$5\% edge density) }
  \label{tab:netinf-results}
  \setlength{\tabcolsep}{10pt}
  \begin{tabular}{llc}
    \toprule
    \textbf{Network} & \textbf{Method} & \textbf{Corr} \\
    \midrule
    \multirow{2}{*}{Random}
      & \textsc{NetRate} & 0.4596 \\
      & \textsc{PANDEN} & \textbf{0.9590} \\
    \midrule
    \multirow{2}{*}{Hierarchical}
      & \textsc{NetRate} & 0.3816 \\
      & \textsc{PANDEN} & \textbf{0.9635} \\
    \midrule
    \multirow{2}{*}{Core-periphery}
      & \textsc{NetRate} & 0.1378 \\
      & \textsc{PANDEN} & \textbf{0.9122} \\
    \bottomrule
  \end{tabular}
\end{table}

\begin{table}[!t]
  \centering
  \caption{Recovered $A$ correlation on dense synthetic networks}
  \label{tab:dense-correlation}
  \setlength{\tabcolsep}{4pt}
  \begin{tabular}{llcc}
    \toprule
    \textbf{Network} & \textbf{Method} & \textbf{512 nodes} & \textbf{1024 nodes} \\
    \midrule
    \multirow{3}{*}{Hierarchical}
      & \textsc{FIM}     & 0.6416 & 0.6159 \\
      & \textsc{NMF}     & 0.6998 & 0.2995 \\
      & \textsc{PANDEN} & \textbf{0.8116} & \textbf{0.7404} \\
    \midrule
    \multirow{3}{*}{Core-periphery}
      & \textsc{FIM}     & 0.4152 & 0.1148 \\
      & \textsc{NMF}     & 0.2748 & 0.1730$^{\dagger}$ \\
      & \textsc{PANDEN} & \textbf{0.5289} & \textbf{0.3612} \\
    \bottomrule
  \end{tabular}
\end{table}

\begin{figure*}[!t]
  \centering
  \includegraphics[width=\textwidth]{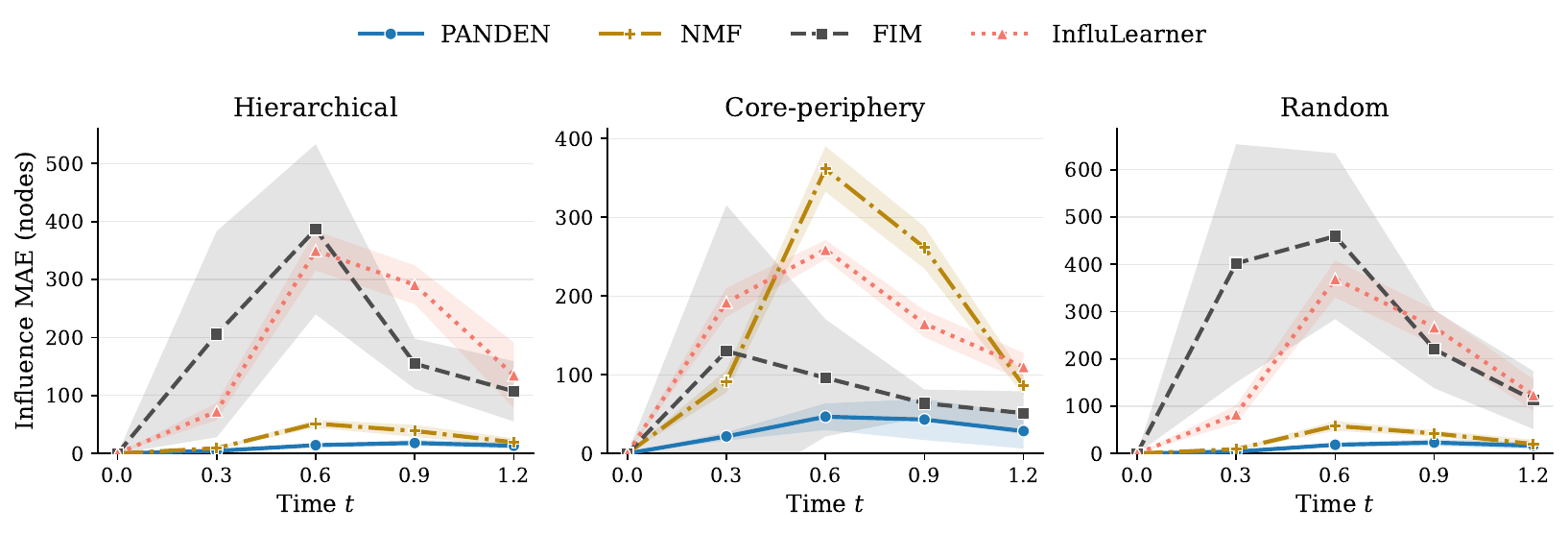}
  \caption{Test-set influence MAE on the 1024-node benchmark (five networks per
  network structure; mean $\pm1$ SD).}
  \label{fig:influence_mae_forecasting}
\end{figure*}

\subsection{Synthetic Future Prediction}
This experiment is designed to evaluate the future prediction
performance of PANDEN on synthetic diffusion networks. We compare
PANDEN with NMF \cite{he2020nmf}, FIM \cite{huang2024scalable}, and InfluLearner\footnote{\url{https://dunan.github.io/InfluLearner.html}} \cite{du2014Influence}. 
InfluLearner directly estimates influence from source sets and does not recover the underlying transmission matrix $\hat{A}$; therefore, it was not included in the previous structure-recovery experiment.

We use SNAP to generate hierarchical, core-periphery, and random
networks with exponential transmission using the same parameters as the preceding experiments. Each graph contains 1024 nodes and 30,720 edges. We generate 200 source sets by randomly selecting 1 to 10 nodes as the source set $S$, and for each source set we produce 100 cascades. For each network structure, we generate five network instances. The data are split into $80\%$ training, $10\%$ validation, and $10\%$ testing. Cascades are simulated to $T=3$ in SNAP. We report the diffusion process before cascade saturation; by $t=1.2$, approximately $85\%$--$94\%$ of the diffusion process has completed.

Future prediction is evaluated using influence mean absolute
error (MAE) over time on the test set, defined as
$\mathrm{MAE}(t)=\frac{1}{|\mathcal{S}_{\mathrm{te}}|}
\sum_{S\in\mathcal{S}_{\mathrm{te}}}
|\sigma_\theta(t;S)-\bar{\sigma}_S(t)|$,
where $\mathcal{S}_{\mathrm{te}}$ contains the distinct test
source sets, and $\sigma_\theta(t;S)$ and $\bar{\sigma}_S(t)$
are the predicted and empirical mean cascade sizes,
respectively.
 Figure~\ref{fig:influence_mae_forecasting} reports the mean and standard deviation across the five network instances for each network structure. Figure~\ref{fig:influence_mae_forecasting} shows that PANDEN achieves the lowest mean influence MAE at most reported time steps across all three network structures. It also exhibits less variation across network instances than FIM and InfluLearner. 

NMF is the strongest baseline on the hierarchical and random networks and captures the overall diffusion shape, although its error remains above PANDEN's at time steps other than \(t=0.3\). NMF behaves differently on the core-periphery networks, and this indicates that NMF has larger sensitivity in training in this network structure for its lack of physics awareness property. 

Other baseline methods exhibit different limitations in these experiments. FIM has relatively large errors and wide standard-deviation bands on the hierarchical and random networks, even though the synthetic transmission times follow the exponential
distribution assumed by FIM. Its weaker performance therefore cannot
be explained by a mismatch in the waiting-time distribution. A
potential limitation is the difficulty of estimating edge-level
transmission parameters in these dense 1024-node networks. With
30,720 edges, multiple possible infectors can explain each activation,
making the underlying transmission structure difficult to identify
from a limited number of cascades. Errors in the recovered transmission
structure can subsequently propagate into influence forecasts.

InfluLearner performs better than FIM at the earliest time point on
the hierarchical and random networks, but its error increases at the
intermediate time steps. One potential limitation is that InfluLearner
performs fixed-time influence estimation, which means that it requires a separate model trained for each prediction time. Thus, predictions at different times
are produced independently rather than being linked by a shared
continuous-time process. In addition, although the experiment contains
200 source sets, each set includes only 1--10 of the 1024 nodes. The
space of possible source combinations therefore remains sparsely
sampled, which may limit its ability to generalize to unseen test
source sets.

Across all three network structures, including the challenging core-periphery case, PANDEN maintains relatively low and stable MAE. PANDEN also avoids by design the out-of-bound probability behavior observed for NMF in the core-periphery setting, which is consistent with its more stable performance in this network structure. Overall, PANDEN captures the diffusion dynamics more consistently and provides stable future predictions across all three network structures.


\subsection{Experiments on Real-World Social Network Data}
The last experiment is to evaluate the cascade forecasting
performance of PANDEN on real-world diffusion data. 
We use the Weibo dataset introduced in the DeepHawkes study by Cao et al
\cite{cao2017deephawkes}. Weibo is a microblogging platform whose information propagation mechanism is similar to Twitter/X. The dataset contains
119,313 messages recorded on June 1, 2016. From an initial set of
1,193,113 cascades, we first remove 104,428 self-infected cascades to
establish a source-clean dataset. We then rank the remaining cascades
by popularity and pool user frequencies across the 1,000 most-retweeted
messages, selecting the 1,000 most frequent users. User frequency is computed across the selected cascades by counting each user once for every cascade they initiate and once for every occurrence in a recorded retweet path.
Repeated occurrences of the same user across paths are counted separately. The source-clean
data are filtered to retain the 4,500 cascades rooted at one of these
top-1,000 users, and the observed retweet events in each cascade are
restricted to this user subset. Cascades containing fewer than two
nodes after filtering are removed. This procedure yields a final
dataset of 784 cascades involving 698 active nodes, where an active node is a user appearing as a source or retweeter in at least one retained cascade, which is divided into an 80/10/10 split consisting of 627 training, 78 validation, and 79 testing cascades. We evaluate future prediction using influence MAE at the final time step.

Then, we compare PANDEN with NMF\cite{he2020nmf}, FIM\cite{huang2024scalable}, InfluLearner\cite{du2014Influence} and IMINFECTOR\footnote{\url{https://github.com/geopanag/IMINFECTOR}}
\cite{panagopoulos2022iminfector}. For IMINFECTOR, it has influence estimation component other than the influence maximization part, and it considers only a single source node, which is suitable for the Weibo dataset. Thus it is not included in the previous multi-source node synthetic experiment. 

\begin{figure}[!t]
    \centering
    \includegraphics[width=0.85\columnwidth]{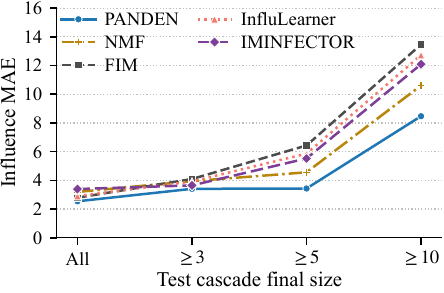}
    \caption{Influence MAE of five methods on the full test set (All) and subsets containing cascades with at least 3, 5, and 10 nodes.}
    \label{fig:real-world_data}
\end{figure}

Figure~\ref{fig:real-world_data} reports the results on the complete test set and cascade test subsets in longer length. PANDEN achieves the lowest final time MAE across all four
cascade-size testing subsets. FIM is competitive on the complete test set, but its error increases substantially for larger cascades. NMF remains
competitive, while InfluLearner and IMINFECTOR show larger prediction errors as the cascade size increases.

The baseline methods exhibit different possible limitations in this real-world setting. The increasing error of FIM on longer cascades suggests that its exponential transmission-time assumption is less flexible for the heterogeneous propagation behavior of large real-world cascade data. 
The lack of physics awareness property in NMF causes challenges in stability and effectiveness during parameter training. 
InfluLearner estimates
influence at a fixed time point and must be trained independently for
different prediction times; therefore, it does not enforce a
consistent diffusion trajectory across time and depends strongly
on adequate source-set coverage. IMINFECTOR similarly predicts influence
primarily from the cascade source sets. It neither conditions on the
observed cascade nor models the evolving diffusion state, and its
embeddings cannot directly represent sources absent from training.
This limitation is particularly important in the long cascade
subset, where only three of eight source nodes were observed during
training.

Overall, PANDEN provides the most consistent forecasting performance
as cascade size increases while using a single continuous-time model
across the full prediction-time range.

\section{Conclusion}
This study examined whether physics-aware continuous-time learning can jointly recover latent transmission structure and forecast future cascade growth from source-set and infection-time observations. Across random, hierarchical, and core-periphery benchmarks, PANDEN achieved stronger transmission-matrix recovery than the evaluated alternatives, including on dense networks with 1024 nodes. It also produced lower forecasting errors at most tested synthetic time points and the lowest final-time error across all evaluated Weibo cascade-size subsets. Moreover, its constrained dynamics remained stable in settings where NMF produced out-of-range probability values. These findings support the use of structurally constrained continuous-time learning for both network inference and influence forecasting.

The current formulation assumes progressive SI diffusion on static directed networks with time-invariant transmission rates. Future work may extend PANDEN to recovery processes and evolving networks and evaluate it under broader transmission-time distributions. For extremely large social networks, PANDEN may be combined with compartment modeling to aggregate nodes of similar features into communities for influence prediction with much lower computational cost. The PANDEN framework also indicates the potential of further improvements by incorporating useful diffusion properties into the modeling.

\ifCLASSOPTIONcompsoc
  \section*{Acknowledgments}
\else
  \section*{Acknowledgment}
\fi
The research of S. Zhang is partially supported by the Jenison Fund of the Michigan State University.
The research of Y. Yang is partially supported by the NSF grants DMS-2237534 and DMS-2220373.
The research of X. Ye is partially supported by the NSF grants DMS-2409868, DMS-2510830.

\bibliographystyle{IEEEtran}
\bibliography{references}

\begin{IEEEbiographynophoto}{Shuyang Zhang}
received the B.S. degree with a double major in applied mathematics and cognitive science from the University of California, San Diego, CA, USA, in 2022. She is currently working toward the Ph.D. degree in computational mathematics, science, and engineering at Michigan State University, East Lansing, MI, USA. Her research interests include network diffusion and computational modeling of brain dynamics.
\end{IEEEbiographynophoto}

\begin{IEEEbiographynophoto}{Yang Yang}
received his bachelor's degree in mathematics from Zhejiang University, Hangzhou, China in 2009, and Ph.D.~degree in mathematics in 2014 from University of Washington, Seattle, USA. He was a Golomb Visiting Assistant Professor at the Department of Mathematics, Purdue University, West Lafayette, USA from 2014 to 2017. He is currently an Associate Professor at the Department of Computational Mathematics, Science and Engineering, Michigan State University, East Lansing, USA. His research interests include inverse problems, mathematical modeling, and machine learning.
\end{IEEEbiographynophoto}

\begin{IEEEbiographynophoto}{Xiaojing Ye}
received his bachelor's degree in mathematics from Peking University, Beijing, China in 2005, his master's degree in statistics in 2009 and Ph.D.~degree in mathematics in 2011 from University of Florida, Gainesville, Florida, USA. He was a Visiting Assistant Professor at School of Math, Georgia Institute of Technology, Atlanta, Georgia, USA from 2011 to 2013. He is currently a Professor at the Department of Mathematics and Statistics, Georgia State University, Atlanta, Georgia, USA. His research interests are in applied and computational mathematics, including optimization and optimal control, scientific computing, and deep learning. 
\end{IEEEbiographynophoto}

\end{document}